\documentclass[aps,prfluids,twocolumn,superscriptaddress,nofootinbib,floatfix]{revtex4-2}
\usepackage{graphicx}
\usepackage{amsmath,amssymb}
\usepackage{bm}

\graphicspath{{figures/}}

\begin{document}

\title{Computing with convection: a frustrated ring of water cells as a clocked accumulator}

\author{Vladimir A. Baulin}
\email{vbaulin@synthetix.institute}
\affiliation{Synthetix Institute, Keizersgracht 241, 1016 EA Amsterdam, The Netherlands}

\date{\today}

\begin{abstract}
A ring of water cells heated from below computes without electronics: the flow itself stores the number and does the
arithmetic. Thin glass partitions separate the cells, and each cell holds one convection roll. Heat passing through the
glass makes neighbouring rolls turn in opposite directions, so in a ring with an odd number of cells one pair must turn
alike. The position of this pair is the stored number. It is written when the water begins to move and kept for as long
as the water is heated. Each time the heating is raised and lowered, the pair moves by one cell in either direction or
stays in place, and temperature differences of a few thousandths of a degree decide which. In this way the ring counts,
adds and subtracts, and selects which inputs enter the sum. The heating is both the power supply and the clock. In
simulations in two and three dimensions the ring carried out all of these operations as predicted. The stored number
then steers the heat: it decides on which side of a heated cell more heat is lost.
\end{abstract}

\maketitle

\section{Introduction}

A layer of fluid heated from below conducts heat without motion until the temperature difference across it reaches a
critical value, beyond which buoyancy overcomes viscous and thermal diffusion and the fluid organises into convection
rolls~\cite{Bodenschatz2000}. Rayleigh--B\'enard convection is the standard setting in which pattern formation,
secondary instabilities and the transition to time-dependent flow have been worked out in detail. Above onset, straight
rolls of a given wavelength are stable inside a bounded region of the plane of Rayleigh number and wavenumber, and they
lose stability at its edges through a sequence of secondary instabilities whose nature depends on the Prandtl
number~\cite{Busse1978,ClEverBusse1974,BusseClever1979}. In closed containers the sidewalls select the number and
orientation of the rolls, several steady patterns can be stable at the same heating, and the pattern that is reached
depends on the path followed by the heating~\cite{Gelfgat1999,MizushimaAdachi1997,MizushimaNakamura2003}. The
thermal properties of the walls enter as well: conduction in the walls changes the stability of the fluid, and the
flow states and heat transport depend on the sidewall boundary conditions~\cite{Catton1972,Reiter2022}. Convection in confined cells is
therefore a fluid system with many coexisting steady states, in which the state reached carries information about the
history of the driving.

The simplest such record is the sense of rotation of a single roll. A roll that turns clockwise and its mirror image
are equally stable, and the conducting state loses stability to both together through a pitchfork bifurcation. Which
sense is chosen is decided by small asymmetries of the heating and by fluctuations while the heating crosses onset, and
it is kept for as long as the heating is maintained. Noise at the onset of convection has been studied
directly~\cite{HohenbergSwift1992,Venturi2010}. When a pitchfork is crossed at a finite rate, the transition is delayed
and the state that appears retains a memory of the conditions at the crossing~\cite{MandelErneux1987}, and the
probability of each outcome follows a closed law in the ratio of the bias to the noise and to the rate of the
sweep~\cite{KondepudiNelson1984,KondepudiNelson1985}. A material records an event in this way whenever a slowly varying
control carries it through an instability and a weak signal present at that moment selects the state in which it
settles~\cite{Keim2019}. One cell therefore stores one bit, written at onset.

Cells coupled to one another store more than independent bits. Thermosyphon loops and coupled convection loops follow
Lorenz-type equations~\cite{Saltzman1962,Lorenz1963}, and coupled loops have been studied as double-loop systems
and as coupled Lorenz oscillators~\cite{Ehrhard1989,DavisRoppo1987}. Neighbouring rolls in an open layer turn in
opposite senses, like meshing gears, and even in turbulent convection two adjacent rolls interact
strongly~\cite{BrownJi2023}. When the cells are separated by partitions that stop the flow but conduct
heat, the partition between two rolls turning in opposite senses has fluid moving the same way on its two sides, while
a partition between rolls turning alike separates warm rising water from cold sinking water and carries a large flux
of heat. The coupling through the partitions thus favours alternating senses of rotation, as an exchange interaction
favours antiparallel spins in an antiferromagnet. In a ring of an odd number of cells this preference cannot be
satisfied at every partition, and the ring is frustrated in the sense introduced for spin systems~\cite{Toulouse1977}.
The frustration leaves exactly one partition between rolls turning alike. Its position and the overall sense of
rotation store $2N$ states in a ring of $N$ cells, and the position is a record of a weak signal present while the
heating rose through onset.

Physical systems have long been used to store and process information without electronic circuits. In the parametron
the two phases of a parametrically pumped oscillator store a bit, the modulation of the pump is both the power supply
and the clock, and weak signals present while the oscillation builds up decide the phase~\cite{Goto1959}, and instabilities of fluids and of lasers have long been known to be
analogous~\cite{Haken1975}. Bubbles
in microfluidic channels make logic gates, a flip-flop and a counter~\cite{PrakashGershenfeld2007}; convection cells
joined by heat-conducting links make Boolean gates, with the number of rolls in a cell as the
bit~\cite{Bartlett2022}; and mechanical metamaterials count cycles of their driving~\cite{KwakernaakvanHecke2023}.
These examples raise a question for the fluid mechanics of convection: whether the multiplicity of steady states in
coupled cells can be steered by the heating alone, so that a slowly varying heat input stores a multi-valued variable,
changes it in prescribed steps and leaves a measurable effect on the later transport of heat.

This paper shows that a ring of water cells does so once the heating is raised well above onset. The defect that marks
the stored position then has two stable forms, a partition between rolls turning alike and a cell holding two
counter-rotating rolls, and both are stable over a finite range of heating. A heating cycle across this range passes
two bifurcations at which the ring chooses between mirror images. Small signals present at these two moments compare
the two cells beside the defect and move the defect by one cell. A signal shared by all cells makes the ring count
heating cycles, and a signal whose sign changes from cycle to cycle is added to the stored position, while the signal
present during cooling decides whether the addition takes place. The heating cycle
is the clock and the power supply, and the fluid itself keeps the state between cycles. The two forms coexist in
two-dimensional simulations and, for a trough narrow enough to keep the roll axes along the radius of the ring, in
three-dimensional ones, where the counter works in the same way.

The paper is organised as follows. Section~\ref{sec:cell} treats a single cell and the law by which a weak bias writes
its sense of rotation, and \S\S\,\ref{sec:share}--\ref{sec:odd} introduce the coupling through conducting partitions and
the frustration of odd rings. Writing, storage and erasure of a position are described in
\S\S\,\ref{sec:write}--\ref{sec:regime}. Section~\ref{sec:form} presents the second form of the defect and its range
of stability in two and three dimensions, \S\,\ref{sec:compute} the controlled motion of the defect, counting and
gated addition, and \S\,\ref{sec:transport} the effect of a written sequence on the later transport of heat. A laboratory
realisation is outlined in \S\,\ref{sec:experiment}, and \S\,\ref{sec:discussion} discusses the results.

\section{A single cell}\label{sec:cell}

In a layer of water heated from below, water displaced upward is warmer than its new surroundings, and buoyancy pushes
it further. A disturbance of the vorticity that carries warm water up and cold water down is therefore amplified: a
thermal vortex. For a plane wave of temperature and vorticity with wavenumber $k$, whose wave vector makes the angle
$\varphi$ with the vertical, the Boussinesq equations linearized about the unstable conduction gradient give the growth
rate $\sigma$ from
\begin{equation}
(\sigma + \mathrm{Pr}\,k^2)(\sigma + k^2) = \mathrm{Pr}\,\mathrm{Ra}\,\sin^2\varphi ,
\label{eq:stage}
\end{equation}
in units of the depth $d$ and of the thermal diffusion time $d^2/\kappa$, with $\mathrm{Pr}$ the Prandtl number and
$\mathrm{Ra}$ the Rayleigh number. Buoyancy drives every wave whose wave vector is not vertical; viscosity and diffusion
damp the short ones [Fig.~S1(a)]. On an unbounded gradient this amplification has no scale of its own. It
acts on disturbances whose wavelength and orientation permit growth. The same buoyancy feedback amplifies successive
localized perturbations in a construction of finite-time blow-up for the forced inviscid Boussinesq
equations~\cite{AlpogeBuckmaster2026}; here viscosity and thermal diffusion suppress sufficiently short waves.

In a closed cell the walls admit only disturbances that fit the cell, and the slowest-damped one is a single
roll [Fig.~S1(b)]; in a square cell with rigid, insulating walls it starts at
$\mathrm{Ra} = 2585$~\cite{Gelfgat1999}. The roll grows until the heat it carries has flattened the temperature gradient
in the interior that drives it [Fig.~S1(c)]. This distortion of the mean temperature profile is the
closure that saturates the vortex. The three-mode model of Saltzman and Lorenz~\cite{Saltzman1962,Lorenz1963}
represents this feedback through the circulation $x$, the horizontal temperature difference $y$ that drives
it, and the distortion $z$ that ends its growth. The roll can turn in either sense, and below the onset of time
dependence it keeps the sense in which it started. The cell model describes this feedback;
the no-slip trough and its quantitative thresholds are calculated from the spatially resolved Boussinesq equations.

\section{Thermal coupling through conducting partitions}\label{sec:share}

\begin{figure}[tbp]
\includegraphics[width=\columnwidth]{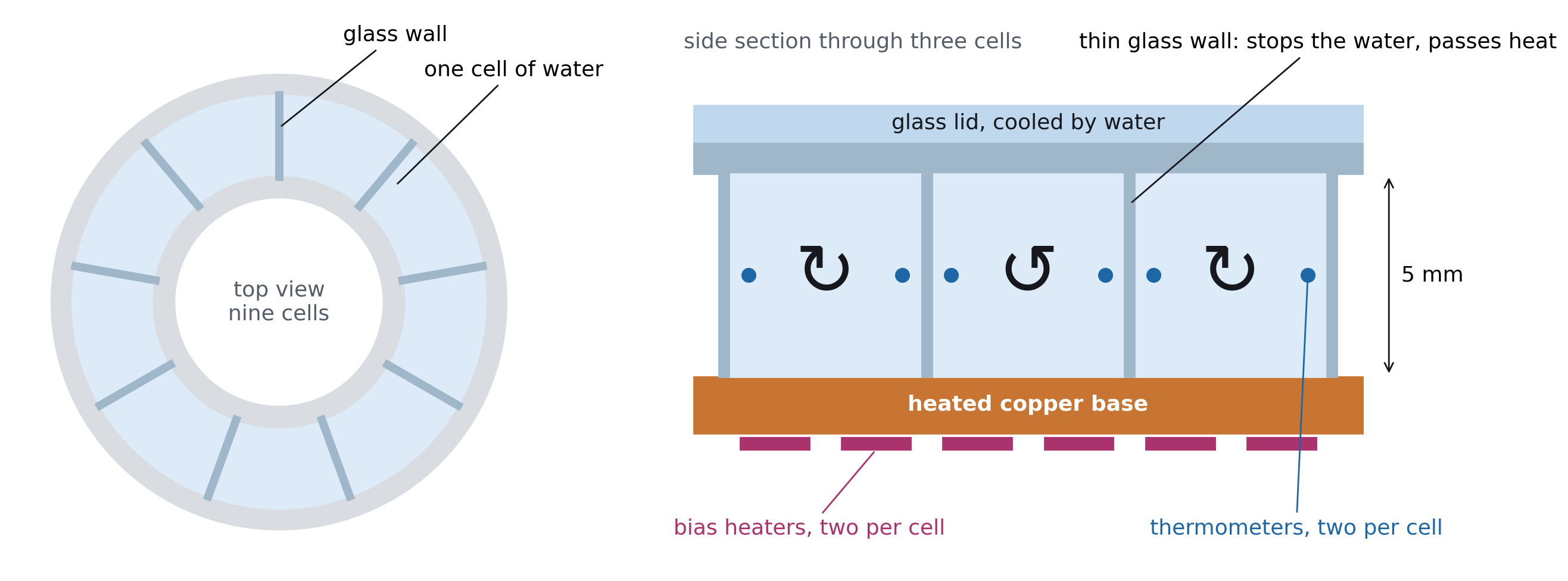}\\[2pt]
\includegraphics[width=\columnwidth]{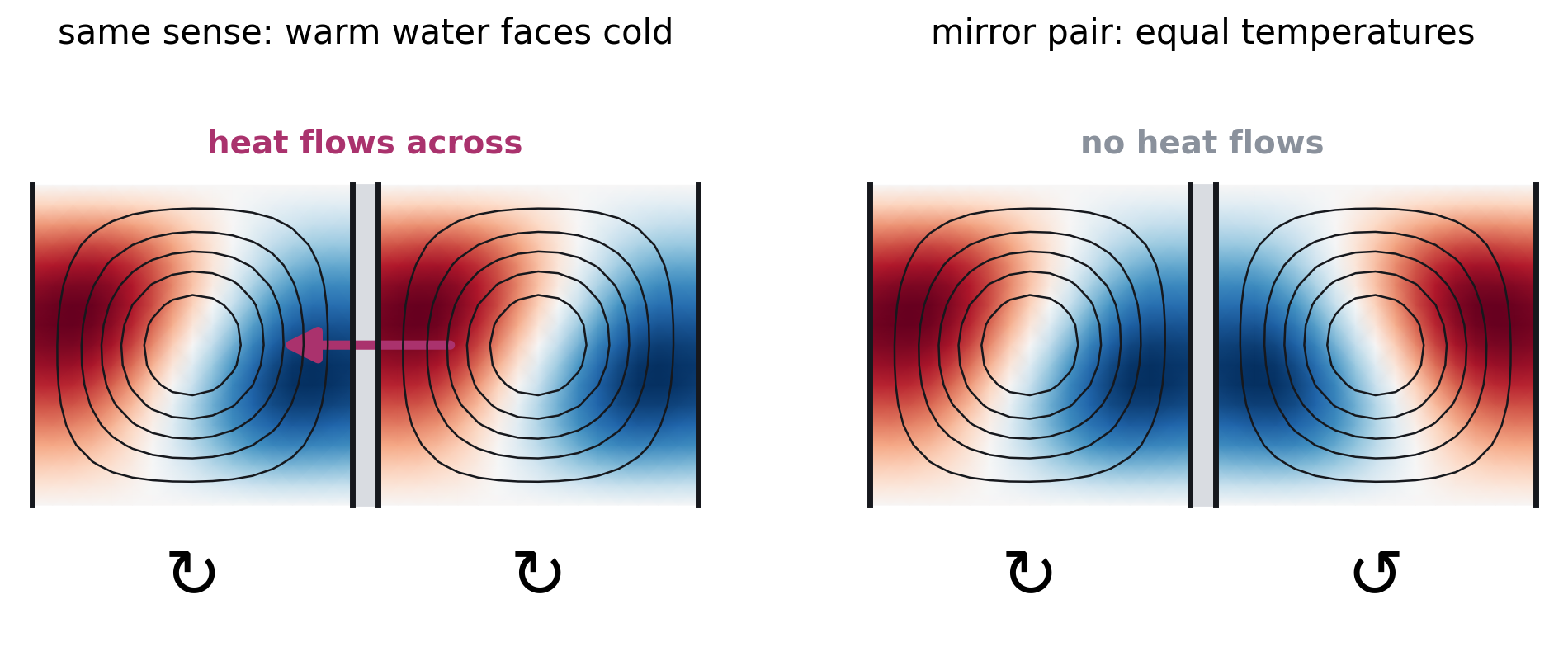}
\caption{(a) A ring-shaped trough of water divided into nine cells by thin glass partitions, heated from below and
cooled from above (top view and side section). (b) Two cells from a simulation of the Boussinesq equations (temperature:
warm red, cold blue; lines: streamlines). Between rolls that turn alike, warm rising water faces cold sinking water and
heat crosses the partition (left); between mirror rolls the temperatures on the two sides are equal and no heat crosses
(right).}
\label{fig:device}
\end{figure}

Consider a ring-shaped trough of water of depth $d$, heated from below and cooled from above, divided by $N$ thin radial
partitions into cells about $d$ wide [Fig.~\ref{fig:device}(a)]. The partitions stop the flow and conduct heat. Each cell contains one roll whose axis points along the radius. Heat crossing a partition couples neighbouring rolls, and the
sign of the coupling follows from the temperatures on the two sides [Fig.~\ref{fig:device}(b)]. When two neighbours turn
in opposite senses, a mirror pair, the water next to their common partition rises on both sides or sinks on both sides;
the two sides have the same temperature, and no heat crosses. When the neighbours turn alike, warm rising water on one
side faces cold sinking water on the other. Heat then flows through the partition and lowers the horizontal temperature
difference that drives both rolls. Mirror pairs therefore begin to convect at a lower heating than pairs that turn
alike.

With the three modes of each cell, this coupling reads
\begin{align}
\dot x_i &= p\,(y_i - x_i), \nonumber\\
\dot y_i &= R\,x_i - x_i z_i - y_i - c\,(2y_i + y_{i-1} + y_{i+1}) + h_i(t), \label{eq:cells}\\
\dot z_i &= x_i y_i - z_i - \eta\,(2z_i - z_{i-1} - z_{i+1}), \nonumber
\end{align}
where $p = 7$ is the Prandtl number of water, $R$ the heating in units of the onset of an isolated cell and $c$ the
conductance of a partition, with each
circulation counted so that the right side of cell $i$ faces the left side of cell $i+1$. The partition between $i$ and
$i+1$ contributes $-c\,(y_i + y_{i+1})$, which vanishes for a mirror pair, $y_{i+1} = -y_i$. Such loop models were
written for two coupled thermosyphons~\cite{DavisRoppo1987,Ehrhard1989}, and the preference of a heat contact for
counter-rotation is known qualitatively~\cite{DavisRoppo1987,Ehrhard1989,BrownJi2023}. In the state of rest the coupling
matrix $2\mathbb{1} + A$, with $A$ the adjacency matrix of the ring, has eigenvalues $2 + 2\cos(2\pi m/N)$, and the
pattern that starts first is the one with the smallest eigenvalue.

\section{Frustration in rings of an odd number of cells}\label{sec:odd}

For even $N$ the alternating pattern makes every neighbour a mirror image, costs no heat flow and starts at the onset of
an isolated cell. For odd $N$ alternation cannot close: going once around the ring the sense would have to change $N$
times, an odd number, and return to its starting value. Every partition favours opposite senses, and the conditions of
the $N$ partitions cannot all be met around the loop; this is frustration in the sense introduced for spin
glasses~\cite{Toulouse1977}. The smallest eigenvalue, $2(1-\cos\pi/N)$, then belongs to a degenerate pair of staggered
twisted waves,
\begin{equation}
x_i \propto (-1)^i \cos\!\left(\frac{\pi i}{N} + \phi\right),
\label{eq:pair}
\end{equation}
which start at $R_c = 1 + 2c\,(1 - \cos\pi/N)$. The phase $\phi$ is free in the linear theory. Where the cosine changes
sign, two neighbours turn alike, so the phase sets the position of the partition between rolls of the same sense, and
the amplitude of the wave is smallest next to it. Shifting the pattern by one cell while reversing every sense, and
reflecting the ring, map the pair onto itself; the nonlinear terms retain $2N$ preferred phases, one for each position
of the partition and each overall sense.

\begin{figure}[tbp]
\includegraphics[width=0.62\columnwidth]{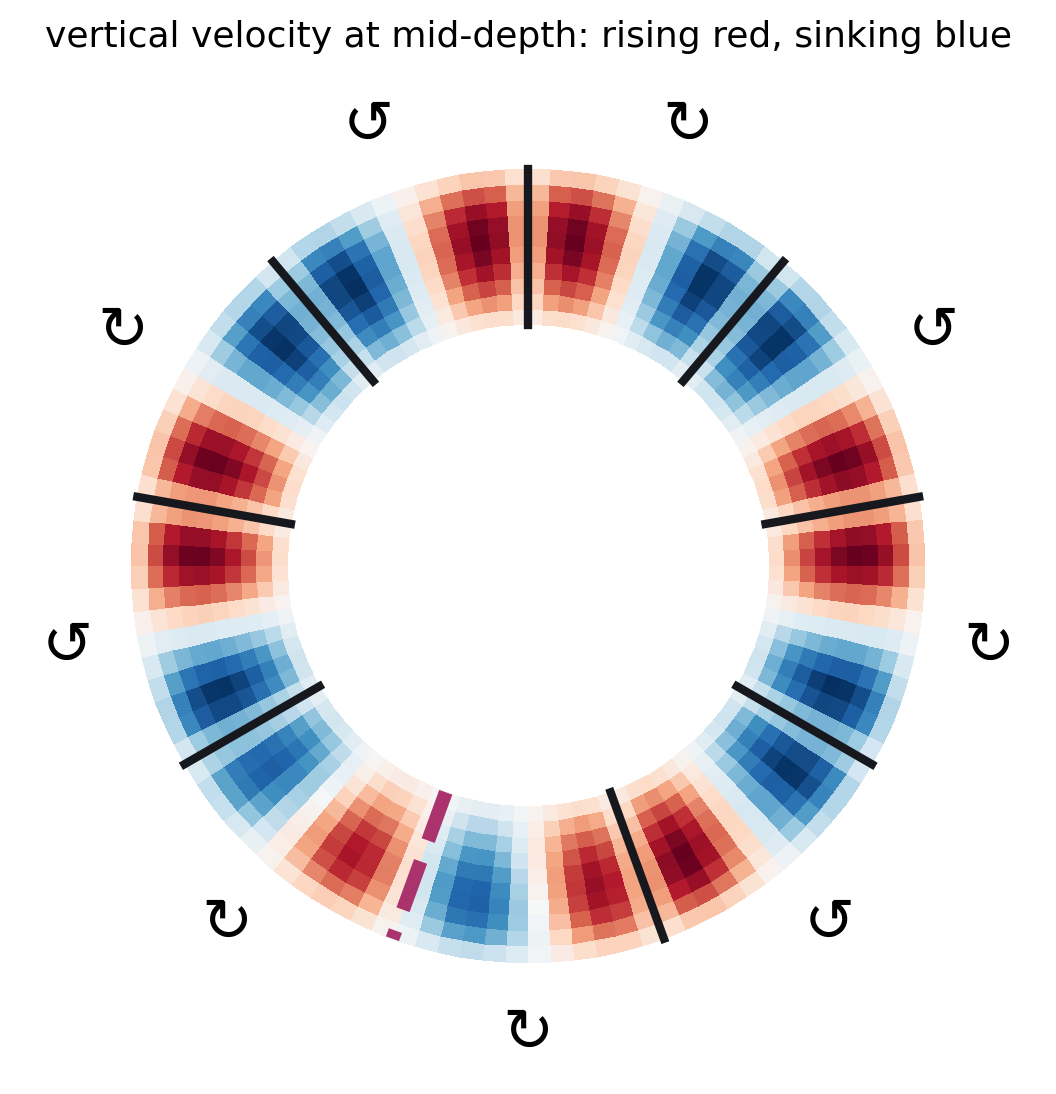}\\[2pt]
\includegraphics[width=\columnwidth]{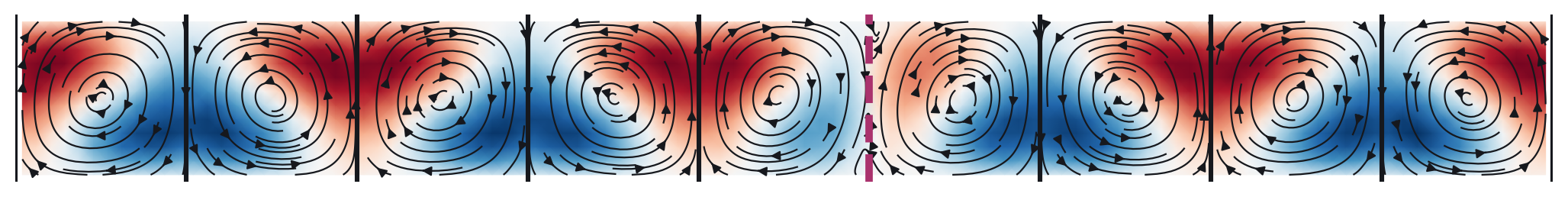}
\caption{Three-dimensional simulation of the trough of Fig.~\ref{fig:device}(a) after a write and storage at twice the
onset. (a) Vertical velocity at mid-depth (rising red, sinking blue) and the senses of rotation; the dashed partition
separates the two rolls that turn alike. (b) Temperature and streamlines in a vertical section along the ring.}
\label{fig:ring}
\end{figure}

In direct simulations of the two-dimensional Boussinesq equations for water (Pr $= 7$; partitions of glass), rings of three and
five cells started from random disturbances at twice the onset settle with exactly one such partition in every run;
with insulating partitions the same rings settle with one, three or five. A three-dimensional simulation of nine cells
in an annular trough, with curvature and the inner and outer walls included, gives the same selection
(Fig.~\ref{fig:ring}). For glass partitions one twelfth of the depth thick, the coupling obtained from the onsets of the
first two pairs of modes is $c \approx 0.1$; the higher levels give larger values, up to $0.2$ for the pattern of all
cells turning alike, so the cosine dependence of the levels holds only approximately in the fluid [Supplemental
Material (SM)]. In these calculations a partition passes heat across its thickness. A glass plate also conducts heat
along its height and stores heat; with both included, the onset of the ring of five rises by $10\%$, the ratio of the
first two onsets stays at $1.18$, and $c = 0.084$ (SM). The thresholds of Secs.~\ref{sec:form}--\ref{sec:compute} are
given for both descriptions of the partitions.

\section{Writing a position}\label{sec:write}

To write position $j$, the heating is raised slowly through $R_c$ at a rate $r = \mathrm{d}R/\mathrm{d}t$ while the
bottom of each cell is warmed slightly on one side, in proportion to the target state,
$h_i = h\,(-1)^i\cos(\pi i/N + \phi_j)$. Below onset this heating displaces the state of rest a little along the critical
pair; above onset both components of the pair grow, and fluctuations of the temperature field with intensity $D$ grow
with them. While the amplitude is small the two components are independent and, by the symmetry, grow at the same rate.
Each is then a swept symmetric bifurcation~\cite{KondepudiNelson1984,MandelErneux1987}: with a growth rate that rises
as $a r t$, where $a = \mathrm{d}\lambda/\mathrm{d}R$, the displacement accumulated from the bias and the spread
accumulated from the noise have the ratio
\begin{equation}
z = \frac{\pi^{1/4}\, h_s}{D_s^{1/2}\,(a r)^{1/4}},
\label{eq:z}
\end{equation}
where $h_s$ and $D_s$ are the projections of the bias and of the noise on the mode (SM). At the end of the linear stage
the pair is a Gaussian vector of unit covariance with mean $z(\cos\phi_j, \sin\phi_j)$. Its direction $\theta$ has the
density of a displaced Gaussian projected on the circle~\cite{Rice1944,MardiaJupp2000},
\begin{equation}
f(\theta) = \frac{e^{-z^2/2}}{2\pi}\Big[1 + \sqrt{2\pi}\, z\cos\theta\, e^{z^2\cos^2\theta/2}\,
\Phi(z\cos\theta)\Big],
\label{eq:pn}
\end{equation}
with $\theta$ measured from $\phi_j$ and $\Phi$ the normal distribution function. The nonlinear stage moves the phase to
the nearest preferred direction, so the ring stores position $j$ with the probability that $\theta$ lies within
$\pi/2N$ of $0$ or of $\pi$. For a single component the same construction gives $P = \Phi(z)$, the law of a symmetric
write. The heating is kept between the onsets of the first and second pairs while the amplitude grows, and the bias is removed when the heating stops rising. A ramp that continues through the second onset lets the next pair grow from the noise during the linear stage
and lowers the probability on target (SM).

\begin{figure*}[tbp]
\includegraphics[width=0.9\textwidth]{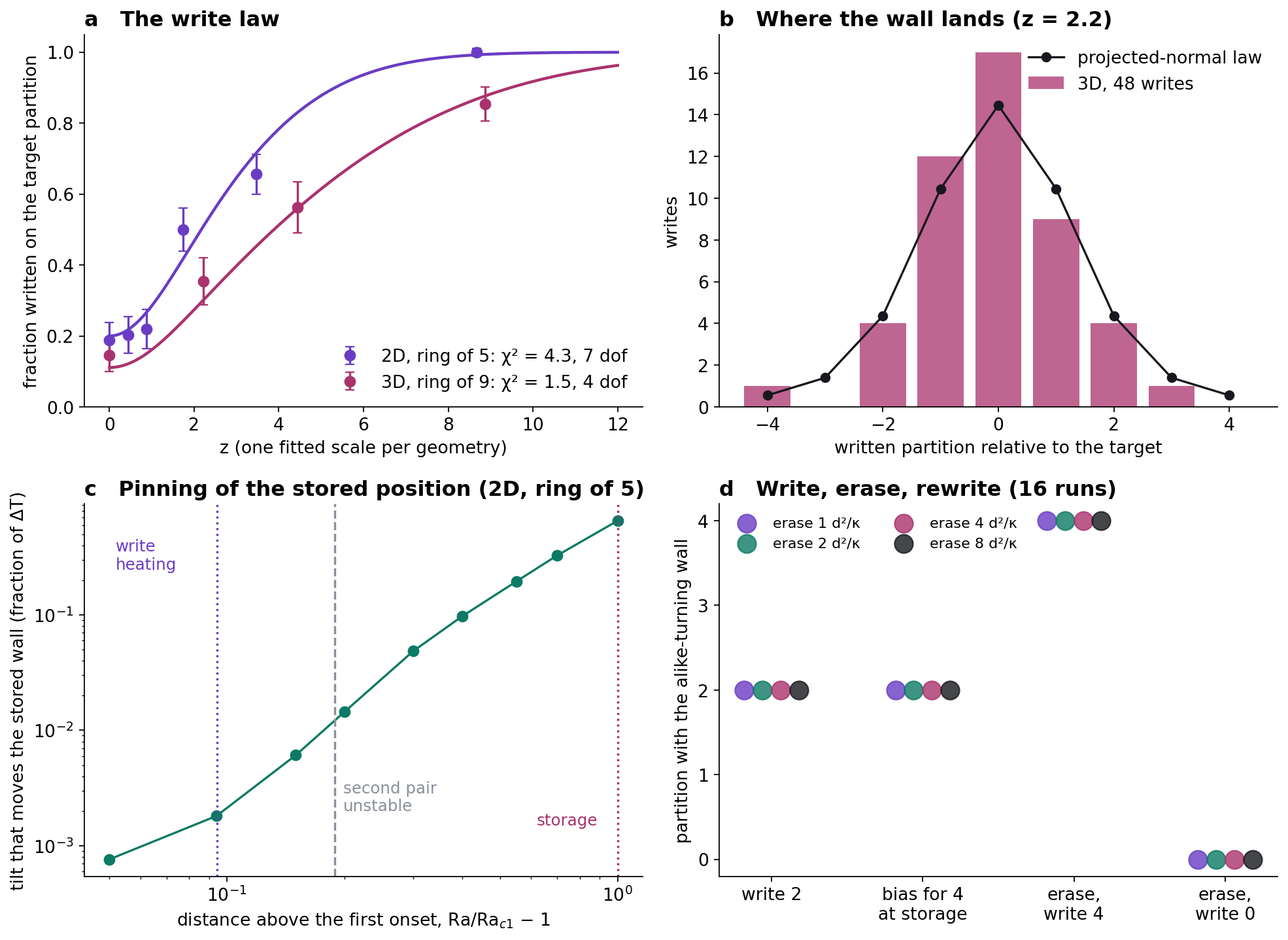}
\caption{(a) Fraction of writes that store the target position against $z$ of Eq.~(\ref{eq:z}) (one fitted scale per
geometry): two-dimensional ring of five cells (64 writes per level) and three-dimensional ring of nine (48 per level);
lines: the law from Eq.~(\ref{eq:pn}). (b) Where the partition between rolls of the same sense is written in three
dimensions at $z = 2.2$, against Eq.~(\ref{eq:pn}). (c) Static tilt of the heating that moves a stored position, against
the distance above the first onset (ring of five, two dimensions). (d) A position written, a write signal for another
position applied at the storage heating, then erasure below onset and two further writes, for four erase times.}
\label{fig:law}
\end{figure*}

Figure~\ref{fig:law}(a) compares the fraction of writes on target with the law for the two-dimensional ring of five
cells and the three-dimensional ring of nine. One scale relating $z$ to the amplitude of the heating pattern is fitted
for each geometry, because the projections in Eq.~(\ref{eq:z}) are not computed from the fluid equations; the shape of
the curve is fixed by $N$. The law describes every bias level, and in three dimensions it also describes where the
missed writes land: on the neighbouring partitions, in the proportions given by Eq.~(\ref{eq:pn})
[Fig.~\ref{fig:law}(b)]. In the cell model, where $h_s$ and $D_s$ are known, the law holds without a fitted scale (SM).
A laser with a complex field and an injected signal~\cite{Haken1975} reaches the same equation for a two-component
amplitude through a continuous phase symmetry instead of frustration, and follows the same law. A skewed phase
distribution of a weakly seeded laser is known for a sudden pump~\cite{RoquesCarmes2023,Pontula2025}, and residual
coupling biases the phase of lasers switched on together~\cite{MartinezPamias2026}; the dependence on the rate of a slow sweep, Eq.~(\ref{eq:z}), has not been reported for these systems (SM).

\section{Branching of the levels and storage}\label{sec:levels}

Above the first onset the heating passes, one after another, the onsets of the higher levels of the ring: the pairs of
twisted waves with $k = 3\pi/N, 5\pi/N, \dots$ and, for odd $N$, the pattern of all cells turning alike, at
$1 + 2c\,[1 - \cos(2m+1)\pi/N]$ in the cell model. Starting from rest, each level would branch at its own onset and
choose its own phase. Starting from a written state, it does not: the nonlinear terms couple each level to powers of the
first. The cube of the wave of Eq.~(\ref{eq:pair}) contains the wave with $k = 3\pi/N$ and phase $3\phi$, so it drives
that higher level even below its own onset. Above their own onsets the higher levels grow faster, while remaining
locked to the phases $(2m+1)\phi$ set by the written wave.

In rings of five, seven and nine cells, raised slowly to three
times the first onset, every higher level stays within $3\times10^{-4}$~rad of its locked phase, and the partition
between rolls of the same sense never moves [Fig.~S2(b); SM]. The ratios of the higher levels to the
first grow toward those of a sharp step, in which every cell turns at full strength and the sign changes at the written
partition: for nine cells they reach $0.33$, $0.19$, $0.14$ and $0.09$ at three times the onset, against $0.35$, $0.23$,
$0.18$ and $0.12$ for the step [Fig.~S2(a)]. As these harmonics strengthen the cells beside the
frustrated partition, the initially smooth twisted wave approaches a pattern of nearly full-strength rolls separated
by a narrow wall [Fig.~S2(c)]. In a ring of $N$ cells the sequence ends after $(N+1)/2$ levels.
Their phases remain fixed by the original write, so the finer spatial structure retains the same junction position.

The static tilt of the heating needed to move the wall to the next partition rises
steeply with the heating, by almost three orders of magnitude between just above onset and twice the onset
[Fig.~\ref{fig:law}(c)], fastest beyond the onset of the second level. A position is therefore written near onset and
stored at about twice the onset. At the storage heating a write signal applied for ten times the thermal diffusion time
over the depth leaves the wall in place, and fluctuations that displace a position kept at the write heating leave a
stored one unchanged (SM). In a channel without partitions the rolls have a continuous phase that drifts by diffusion
even at twice the onset; the partitions make the stored position discrete.

Lowering the heating below onset erases the record: the rolls decay and the next rise through onset writes a new
position chosen by the signal present at that time [Fig.~\ref{fig:law}(d)]. How long the heating must stay below onset
depends on the strength of the next write. Below onset the old rolls decay at the rate given by the linear theory, and
whatever flow remains when the heating rises again adds to the new bias as a second displacement of the critical pair.
After a short erase a weak write therefore lands between the old and the new position; after two diffusion times or
more the written positions cannot be told apart from those written into a fresh ring [Fig.~S4(b); SM],
and a strong write needs one. The same sequence of write, storage, ignored signal and two further writes succeeds in three
dimensions, where the tilt that moves a stored wall rises with the heating as in two (SM).

\section{Operation}\label{sec:operation}

During the rise through onset, a small heater under the base or a warm object touching it can warm a single cell.
The warm spot projects on the critical pair along the direction in which the wave of Eq.~(\ref{eq:pair}) is strongest
at that cell. In this direction the partition between rolls of the same sense lies opposite the warmed cell.
The ring stores that partition
[Fig.~S4(a)]; in three dimensions a spot of $10^{-4}\Delta T$, a fraction of a millikelvin, wrote it in
every run.

If the heating itself varies slowly through onset (in the simulation a
cycle of three hours for cells $5$~mm deep), each rise through onset is a write, each warm phase a storage and each fall
below onset an erasure. Warm spots present while the heating rises are recorded; spots up to a hundred times stronger
applied during storage, or while the layer is below onset, leave no trace [Fig.~S4(c)]. During each warm phase the ring keeps the position written by the spot that was warm when it began to convect.

\section{Range of steady two-dimensional rolls}\label{sec:regime}

The two-dimensional simulations and the cell model assume rolls whose axes point along the radius and whose state is
steady at the storage heating. In an extended layer of water, straight rolls lose stability to oscillatory and
three-dimensional disturbances only well above onset~\cite{Busse1978,ClEverBusse1974,BusseClever1979}. A stored ring kept at a fixed heating tests this directly (Fig.~S3). In two
dimensions the ring of five stays steady up to sixteen times its first onset, the largest heating applied
($\mathrm{Ra} \approx 4\times10^4$): the circulations change by less than $10^{-4}$ of their size over the second half of this period. The partition between rolls of the same sense stays at its written place up to twelve times the onset; at sixteen times a cell beside it contains two counter-rotating rolls instead (Sec.~\ref{sec:form}), so the defect still marks
the written place. In three dimensions the design of nine cells has stationary circulations up to six times the onset of one
cell ($\mathrm{Ra} \approx 2.3\times10^4$), the wall stays in place, and the rolls keep their axes along the radius: the
radial component carries $11$ to $15\%$ of the velocity. Raised slowly to sixteen times the onset and kept there, it
also keeps stationary circulations and the wall in place (Sec.~\ref{sec:form}). Writing near onset and storing at about twice the onset
therefore operates within the regime of stationary circulations and predominantly radial roll axes.

\section{Two forms of the defect at strong heating}\label{sec:form}

\begin{figure}[tbp]
\includegraphics[width=\columnwidth]{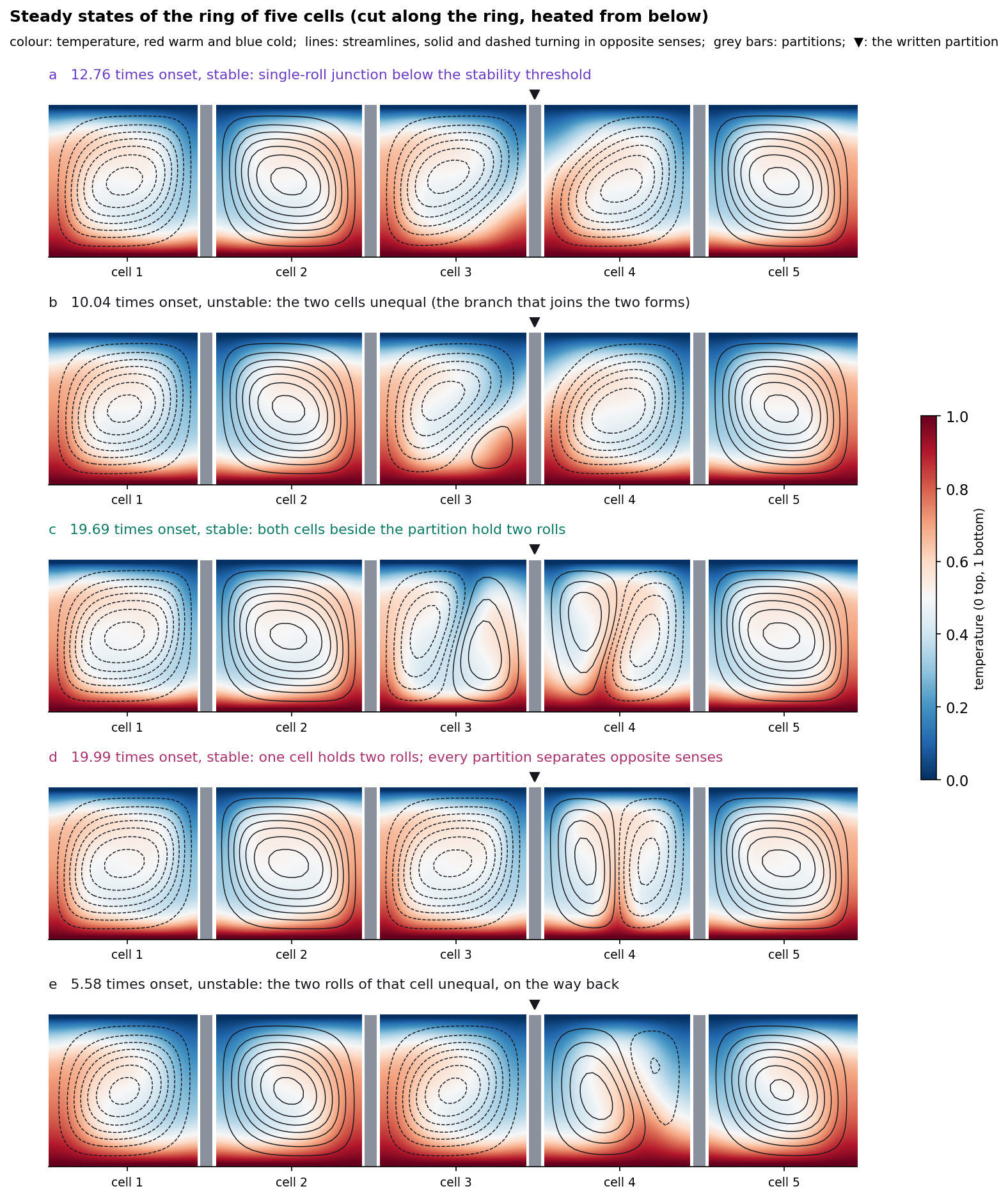}
\caption{The steady states of the centred-advection calculation in Fig.~\ref{fig:bif}(a), cut along the ring of five (temperature, red warm and blue cold;
streamlines, solid and dashed for opposite senses of rotation; grey bars: partitions; $\blacktriangledown$: the written
partition). (a) The partition between rolls of the same sense, just below the pitchfork at $12.76$ times the onset. (b)
The unstable state in which the two cells beside it are unequal ($10.04$). (c) Both cells contain two rolls ($19.69$,
stable). (d) One cell contains two rolls, and every partition separates opposite senses ($19.99$, stable). (e) The unstable
state in which the two rolls of that cell are unequal ($5.58$).}
\label{fig:states}
\end{figure}

\begin{figure*}[tbp]
\includegraphics[width=\textwidth]{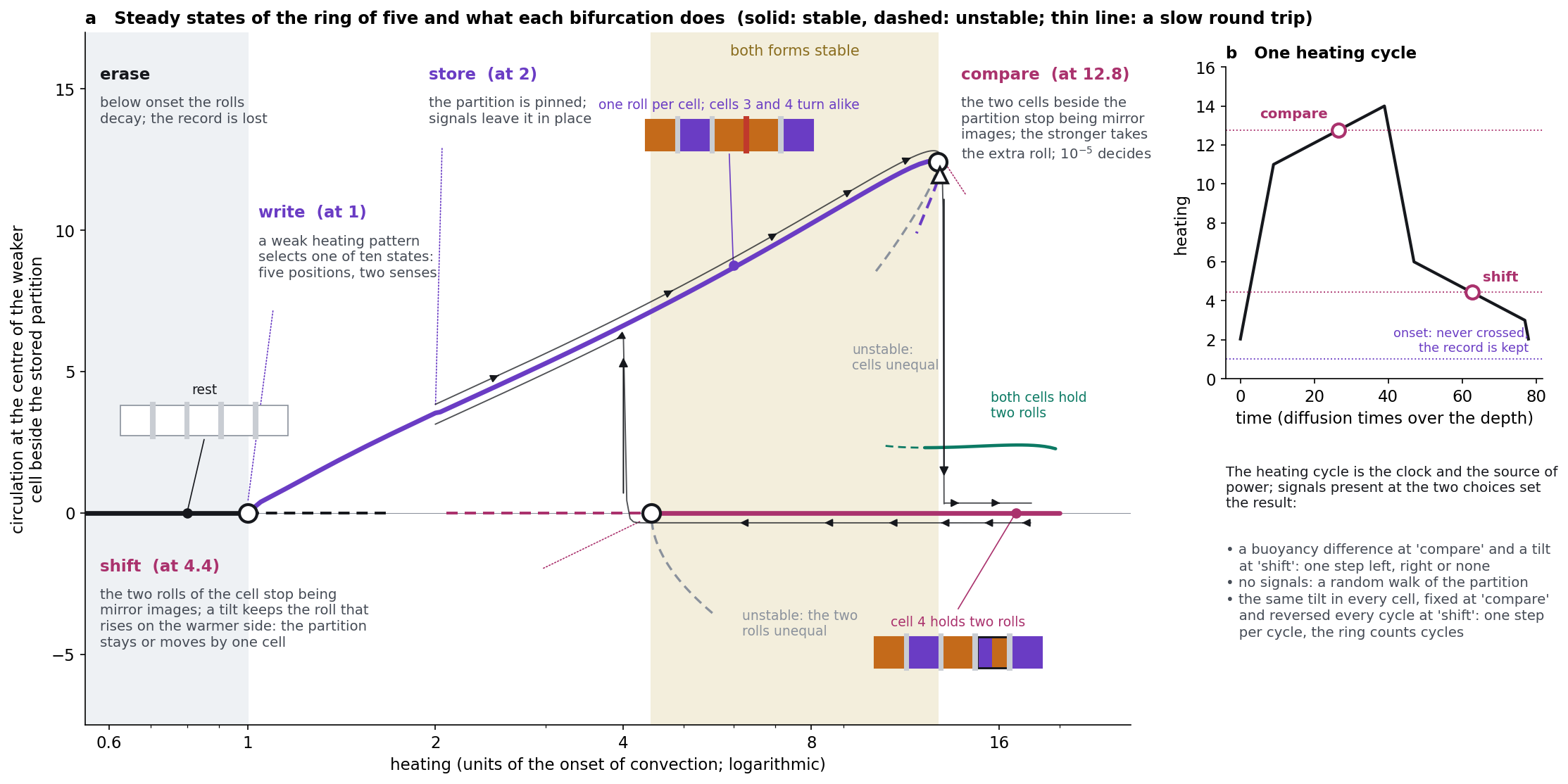}
\caption{The ring of five cells from rest to twenty times the onset ($G = 20$, two dimensions; centred-advection calculation on 24 intervals per cell). (a) Steady states, by the
circulation at the centre of the weaker of the two cells beside the stored partition (zero at rest and when that cell contains two equal rolls), solid where stable and dashed where unstable: rest below onset, the branch with one roll per cell
and a partition between the rolls of cells 3 and 4 (near onset from runs at fixed heating, above twice the onset
from continuation), the branch on which cell 4 contains two rolls, the branch on which both cells do, and the unstable
branches on which the two cells, or the two rolls of one cell, are unequal (grey). Circles: onset and the two
subcritical pitchfork bifurcations ($12.76$ and $4.43$ times the onset); triangle: the fold that ends the partition
branch ($12.85$). Thin line with arrows: a slow round trip with noise, from two to eighteen times the onset and back at
$0.1$ onset units per diffusion time. Shaded: the range in which both forms of the defect are stable. Small pictures:
the senses of the five cells (orange clockwise, purple anticlockwise; red bar: the partition between two cells that turn
alike; outlined: a cell containing two rolls). The labels give what each part of the diagram does in the device. (b) One
heating cycle of Sec.~\ref{sec:compute}, which passes the two bifurcations and stays above onset.}
\label{fig:bif}
\end{figure*}

Above twelve times the onset the stored defect does not remain a partition. A stored ring of five was taken slowly to
eighteen times the onset and back to twice the onset, at $0.1$ onset units per thermal diffusion time [thin line in
Fig.~\ref{fig:bif}(a)]. As the heating rises, the two cells beside the partition between rolls of the same sense stay
nearly equal and weaker than the others: across that partition the rising water of one roll faces the sinking water of
the other, and the heat that crosses it works against both rolls. At $13.05$ times the onset one of the two cells takes a second roll that turns against the first; this heating lies between $13.05$ and $13.3$ for $24$ to $40$ grid intervals per cell and is the same for rings of five, seven and nine cells. The circulation at its centre falls from about $12$ to zero, and every partition of the
ring now separates rolls turning in opposite senses [Fig.~\ref{fig:states}(d)]. The frustration has moved from a
partition into a cell, where two narrow rolls take the place of one roll of the full width.

Figure~\ref{fig:bif}(a) follows the stationary states from rest to twenty times
the onset, including the write at onset (Sec.~\ref{sec:write}) and the two bifurcations at strong heating. The steady states were followed in the heating by
pseudo-arclength continuation, with Newton's method applied to the map that advances the Boussinesq equations over a
fixed time and the stability taken from the leading eigenvalues of that map~\cite{TuckermanBarkley2000}. This diagram uses
the centred-advection discretization on 24 intervals per cell. In that calculation the state with a
partition between rolls of the same sense is stable from onset up to about $12.76$ times the onset, where the growth rate of its least stable disturbance crosses zero. There the two cells beside
the partition stop being mirror images at a subcritical pitchfork bifurcation: the branch on which the two cells are
unequal [Fig.~\ref{fig:states}(b)] is unstable and turns back toward weaker heating, and the partition branch, unstable
beyond the pitchfork, ends at a fold at $12.85$. A slow
ramp leaves this branch shortly after the fold, at $13.05$ for the rate used here.

The state with one extra roll is stable from
$4.43$ times the onset to at least twenty times. At $4.43$ its two rolls stop being mirror images, at a second subcritical
pitchfork whose unequal branch [Fig.~\ref{fig:states}(e)] is again unstable; below it the cell cannot keep two rolls.
Between $4.43$ and $12.76$ times the onset both forms of the defect are stable, and the form the ring takes depends on
whether it was last heated above $12.85$ or cooled below $4.43$; each form is lost where the growth rate of its least
stable disturbance crosses zero [Fig.~S5(a)]. A third state, in which both cells beside the partition contain two rolls [Fig.~\ref{fig:states}(c)], is stable above about twelve times the onset.

Conservative heat advection gives the same two stationary losses of stability, with transition locations that depend
on resolution. On 24, 32 and 40 intervals per cell, the heating crossing lies near $12.58$, $12.78$ and $12.90$ times
the reference onset; the cooling crossing lies near $4.31$, $4.32$ and $4.33$. The last refinement changes these
locations by $0.87\%$ and $0.14\%$, respectively (SM, Sec.~S11). The two forms therefore coexist over a broad range,
with loss of the single-roll junction near thirteen times onset and loss of the extra roll near four times onset.
The values and the fold in Fig.~\ref{fig:bif} are those of the centred scheme; the conservative scheme gives the refined crossings quoted above.

\begin{figure*}[tbp]
\includegraphics[width=\textwidth]{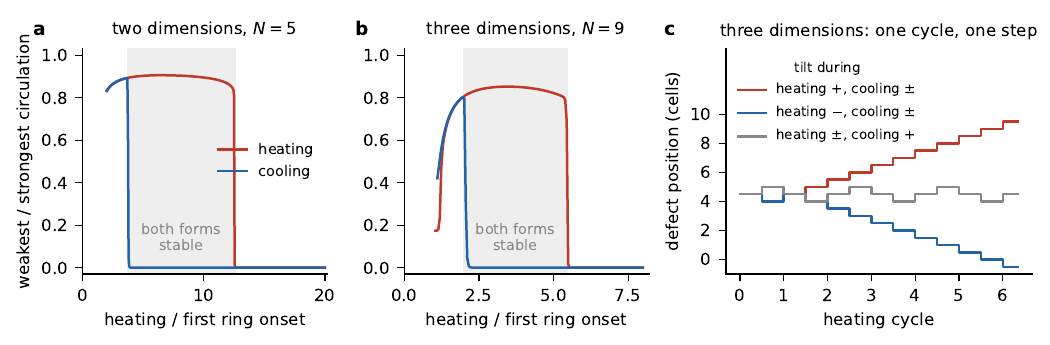}
\caption{The two forms of the defect coexist, and a heating cycle steps the defect in three dimensions. Glass partitions
with conduction and heat storage in all panels; heating in units of the first onset of each ring. (a) Two-dimensional
ring of five cells ($32$ grid intervals per cell), raised from twice to twenty times the onset and lowered again at $0.1$
onset units per diffusion time: the weakest circulation at a cell centre relative to the strongest, which falls to zero
when one cell holds two equal rolls. Shaded: both forms stable. (b) The same for the three-dimensional ring of nine cells
in a trough $0.4\,d$ wide ($16\times12\times16$ points per cell), from just above onset to eight times and back. (c)
Three-dimensional ring of nine: position of the defect during six heating cycles from $1.6$ to $7$ times the onset, for
three assignments of a bottom tilt of $0.3\%$ in every cell (integer: the cell holding two rolls; half-integer: the
partition between rolls turning alike; followed continuously around the ring). Each sequence is the same in all four runs
with independent noise and on grids with $8$ and $12$ radial points.}
\label{fig:coexist}
\end{figure*}

Conduction along the glass and its heat capacity shift both thresholds by a few percent and leave the coexistence intact
[Fig.~\ref{fig:coexist}(a)]. On the same round trip, with the heating in units of the first onset of the ring with glass,
the extra roll forms at $12.35$ times the onset on $24$ intervals per cell and at $12.55$ to $12.6$ on $32$, and the
partition forms again at $3.75$ to $3.8$ and $3.7$ to $3.75$; the description by conductances alone gives $13.05$ and
$3.95$ to $4.0$ on $24$ intervals (SM).

In a periodic layer without partitions the number of rolls changes by
pairs, through the Eckhaus instability~\cite{TuckermanBarkley1990}. The frustrated ring gains only one roll:
in the ring of five the frustrated state has an odd
number of rolls, and one more roll gives an even number, which closes the ring without a partition between rolls of the
same sense. A single square cell also passes from one roll to two at a Rayleigh number of a few times $10^4$, with a
range in which both are stable~\cite{MizushimaAdachi1997,Venturi2010}, and the thermal condition of its side walls moves
the heating at which the single roll gives way~\cite{Reiter2022}. In the ring the change is located at the defect and
driven by the heat that crosses it. The heating at which it occurs falls from $18.7$ to $12.25$ times the onset as the
conductance of the partitions rises from $G=5$ to $G=40$ [Fig.~S5(b)], and no extra roll appears up to
twenty-four times the onset when the partition at the defect is insulating while the others conduct, when every
partition is insulating, or in rings of four and six cells, which have no defect.

At the heating bifurcation either of the two cells beside the frustrated partition can take the extra roll;
Sec.~\ref{sec:compute} measures how a difference between them selects the cell. A difference of
$0.1\%$ in their buoyancy also lowers the heating of the change to $12.95$ times the onset ($12.5$ at a difference of
$3\%$). Without noise during the ramp both cells take an extra roll together at $13.1$ times the onset, which is the
third steady state, and on cooling one of them returns to a single roll at $10.8$ times the onset, below the range in
which that state is stable; with noise one of the two states with a single extra roll is selected before the symmetric
pair can form.

On cooling the extra roll persists down to about four times the onset, a little below the second pitchfork. There the
two rolls of the cell become unequal: the circulation at the centre of the cell leaves the level of the noise near $4.4$
times the onset and grows tenfold for each further decrease of the heating by $0.1$ onset units, until one roll fills the
cell and a partition between rolls of the same sense forms again on one side of it. In $38$ of $56$ round trips with
independent noise of three strengths it forms at the written partition, and in the others at the partition on the other side of the cell.
A position written near onset and stored at twice the onset is therefore unaffected by heating up to twelve times the
onset, and an excursion beyond thirteen times the onset keeps it to within one partition.

Whether the second form exists in three dimensions depends on the width of the trough. In the trough of
Fig.~\ref{fig:ring}, $0.7\,d$ wide, the ring does not reach it. With partitions of glass $0.4$~mm thick ($G = 20$), the
ring of nine cells raised slowly to sixteen times the onset of one cell, kept there for twenty diffusion times and
lowered to twice the onset keeps the written partition throughout, with stationary circulations at sixteen times. On a
ramp to twenty times the onset the two cells beside the partition stop being mirror images near $17.2$ times. Near
$19.2$ times a thin roll of the opposite sense forms in one of them against the partition and disappears within half a
diffusion time; at twenty times the flow is time dependent, with circulations that fluctuate by $2\%$. With partitions
that conduct twice or four times as well, an extra roll appears on the coarsest grid, but it does not survive
refinement: on grids of $16\times14\times16$ and $20\times18\times20$ points per cell no extra roll forms on ramps to
twenty times the onset, and none at twenty-four times on the finest grid at twice the conductance (SM). In this trough the frustration is carried by the partition alone, and the flow becomes
time dependent before the defect can change form.

\begin{figure}[tbp]
\includegraphics[width=\columnwidth]{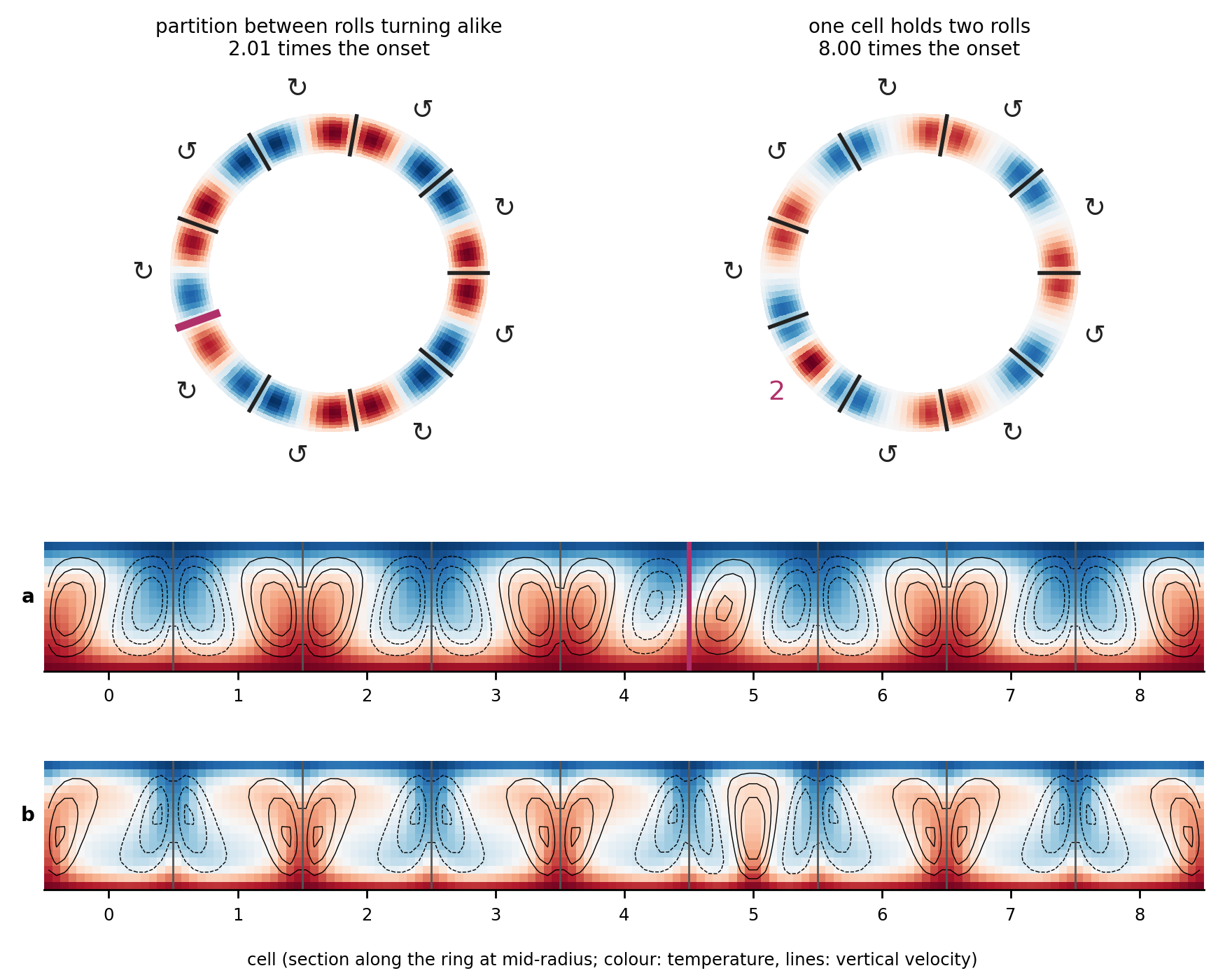}
\caption{The two forms of the defect in the three-dimensional narrow trough (ring of nine, width $0.4\,d$, glass
partitions, $16\times12\times16$ points per cell). Top: vertical velocity at mid-depth seen from above (rising red,
sinking blue), with the sense of each roll; the magenta partition separates two rolls turning alike, and ``2'' marks the
cell holding two rolls. Bottom: temperature in the vertical section along the ring at mid-radius, unrolled (warm red,
cold blue), with contours of the vertical velocity (solid rising, dashed sinking). (a) The partition form, at $2.01$ times
the onset on cooling. (b) The two-roll form at eight times the onset: cell 5 holds a central rising plume between two
sinking sides, and every partition separates opposite senses.}
\label{fig:forms3d}
\end{figure}

A narrower trough reaches the second form while the flow is still steady. With a width of $0.4\,d$ the inner and outer
walls damp motion along the radius more strongly: at onset the radial component carries $3\%$ of the velocity, and the
onsets rise to $\mathrm{Ra} = 6136$ for an isolated cell and $6878$ for the first pair of the ring with glass partitions.
Raised slowly from just above onset to eight times the onset and lowered again, the ring forms the extra roll in one of
the two cells beside the partition near $5.5$ times the onset and keeps it down to about twice the onset
[Figs.~\ref{fig:coexist}(b) and \ref{fig:forms3d}]. With the partitions described by conductances the two thresholds
converge under refinement: $5.25$, $5.30$, $5.60$ and $5.70$ on heating and $2.01$, $2.06$, $2.06$ and $2.11$ on cooling,
for $16\times8\times16$, $16\times12\times16$, $20\times16\times20$ and $24\times20\times24$ points per cell. With
conduction and heat storage in the glass they are $5.54$ and $1.96$ on the first of these grids and $5.44$ and $2.01$ on
the second. The coexistence range of the narrow trough, a factor of between two and three in the heating, is narrower
than in two dimensions but lies well inside the range of steady flow.

\begin{figure*}[tbp]
\includegraphics[width=0.9\textwidth]{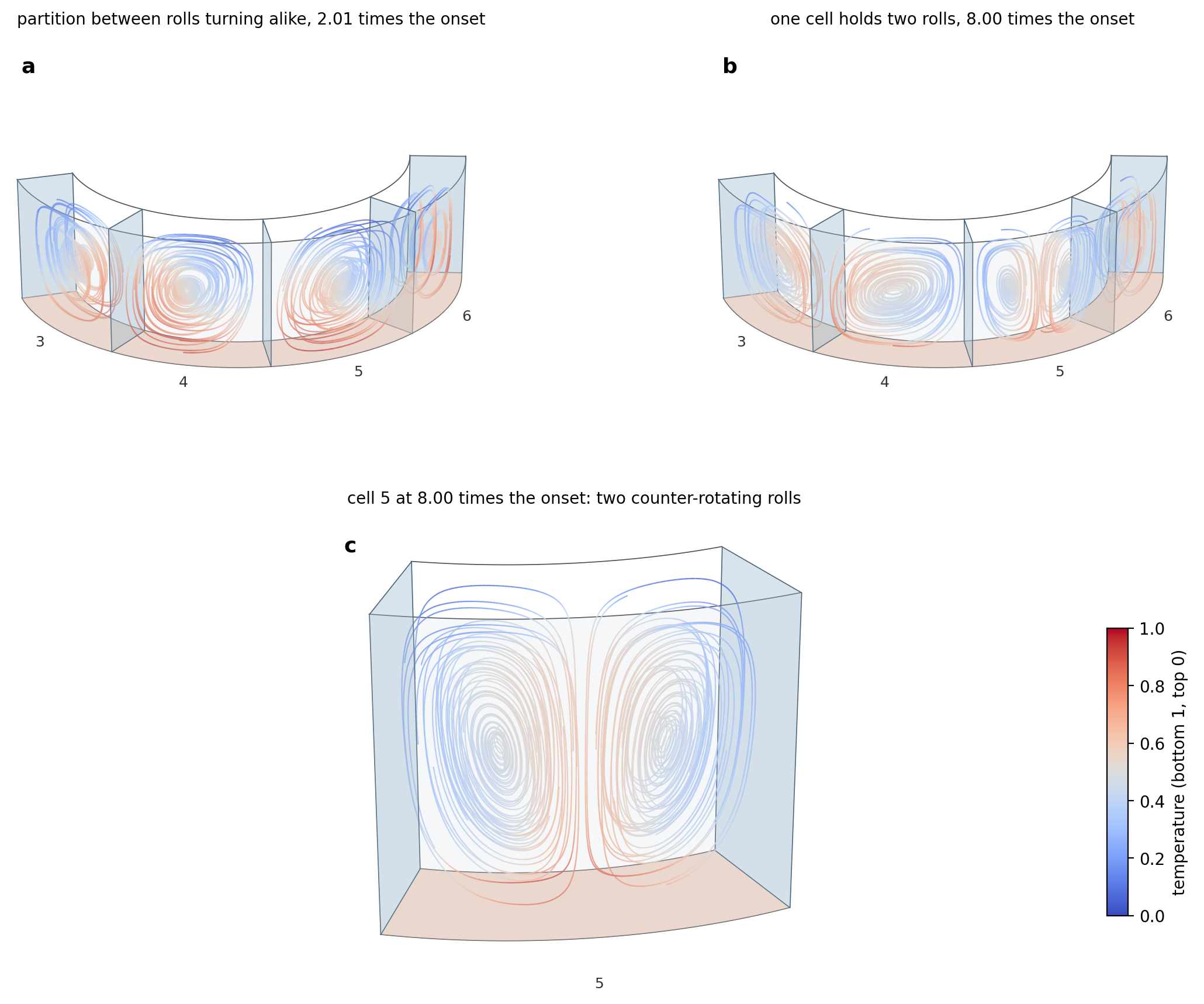}
\caption{Flow inside the three-dimensional narrow trough (ring of nine, width $0.4\,d$, glass partitions,
$16\times12\times16$ points per cell). Lines follow the computed velocity field from seeds at mid-depth, coloured by the
computed temperature (bottom $1$, top $0$); glass partitions are drawn as translucent panes above the heated floor, and the
numbers label the cells. (a) Cells 3 to 6 in the partition form at $2.01$ times the onset. (b) The same cells in the
two-roll form at eight times the onset. (c) Cell 5 of (b): two counter-rotating rolls with warm water rising between
them and cold water sinking along both partitions.}
\label{fig:flow3d}
\end{figure*}

Inside each cell the water turns about an axis along the radius of the ring, so that the flow lines of the computed
velocity are nearly closed loops in planes along the ring (Fig.~\ref{fig:flow3d} and Movie S2). Warm water rises along one partition
and cold water sinks along the other; the slight drift of the loops across the trough is the weak radial motion left by
the inner and outer walls. In the partition form two neighbouring rolls carry water past their common partition in
opposite vertical directions on its two sides, so that the glass separates warm rising water from cold sinking water;
at every other partition the two rolls turn in opposite senses and the water on both sides moves the same way. In the
two-roll form the cell beside the old partition is divided by a central warm plume into two counter-rotating rolls of
half the length, each of which turns opposite to the roll on the far side of its partition.

\section{Controlled motion of the defect, counting and gated addition}\label{sec:compute}

\begin{figure*}[tbp]
\includegraphics[width=\textwidth]{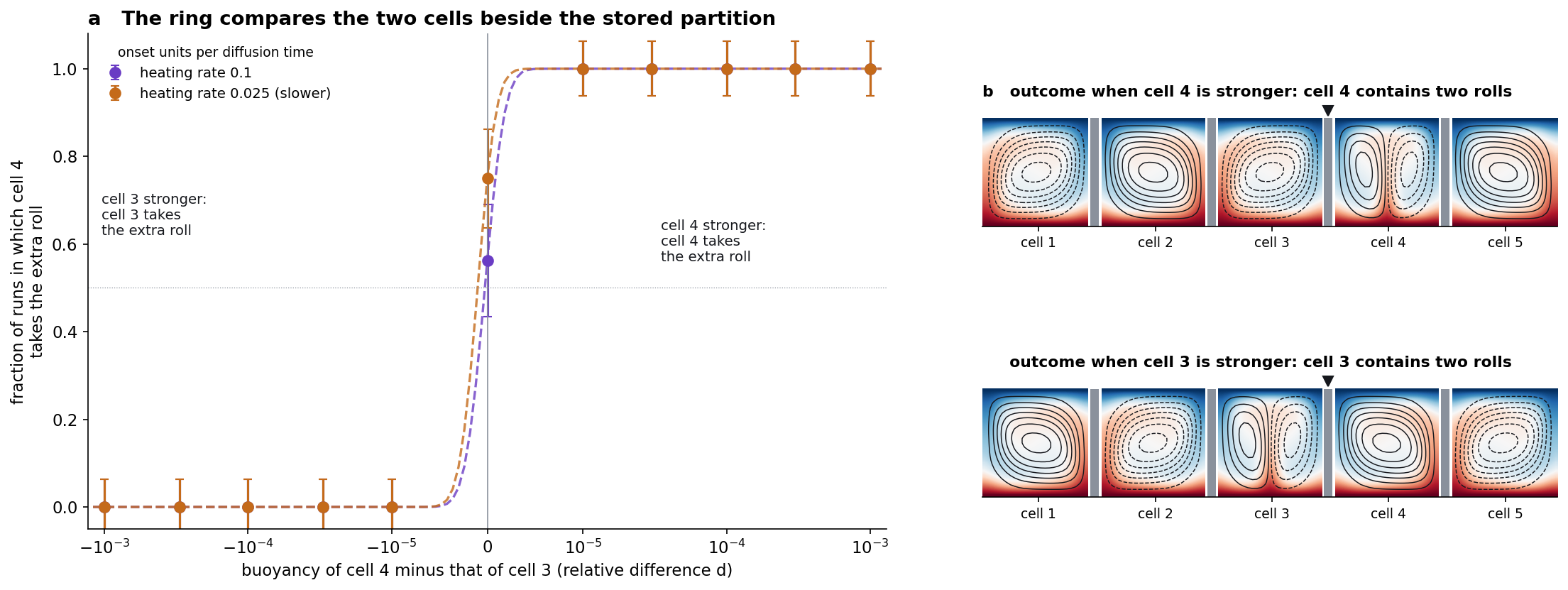}
\caption{The ring compares the two cells beside the stored partition (ring of five, $G = 20$, glass partitions, two
dimensions). (a)
Fraction of runs in which cell 4, rather than cell 3, takes the extra roll, against the relative difference $d$ of their
buoyancy, for two rates of the slow part of the ramp from eleven to fourteen times the onset ($16$ runs per point with
noise; bars: binomial standard errors; lines: fitted normal distribution functions, dashed where no run fell inside the
transition, which is then narrower than the smallest difference tested; away from $d = 0$ the points of the two rates
coincide). At $d = 0$ cell 4 took the extra roll in $9$ of $16$ runs at the faster ramp and in $12$ of $16$ at the
slower. (b) The two outcomes, shown as the state with an extra roll in cell 4 at twenty times the onset, reached on a
slow ramp, and its mirror image.}
\label{fig:comparator}
\end{figure*}

On heating, the two cells beside the partition are mirror images up to the pitchfork
near thirteen times the onset, and the cell that takes the extra roll is chosen there [Fig.~\ref{fig:bif}(b)]. A relative difference $d$ in the
buoyancy of the two cells decides which (Fig.~\ref{fig:comparator}). In rings with glass partitions heated from twice to fourteen times the onset, slowly from
eleven times on and with noise in every run, the cell with the larger buoyancy takes the extra roll. At a ramp rate of
$0.1$ onset units per diffusion time and at a four times slower ramp, every difference of $10^{-5}$ or more was decided
for the stronger cell, in all $80$ runs at each rate; with equal cells the extra roll went to either cell. With the
partitions described by conductances alone the faster ramp still left a transition of width
$|d| \approx 1.2\times10^{-5}$, so the glass does not blur the comparison. The ring thus compares the two cells beside its
stored partition and records the stronger one in the position of the extra roll.

\begin{figure*}[tbp]
\includegraphics[width=\textwidth]{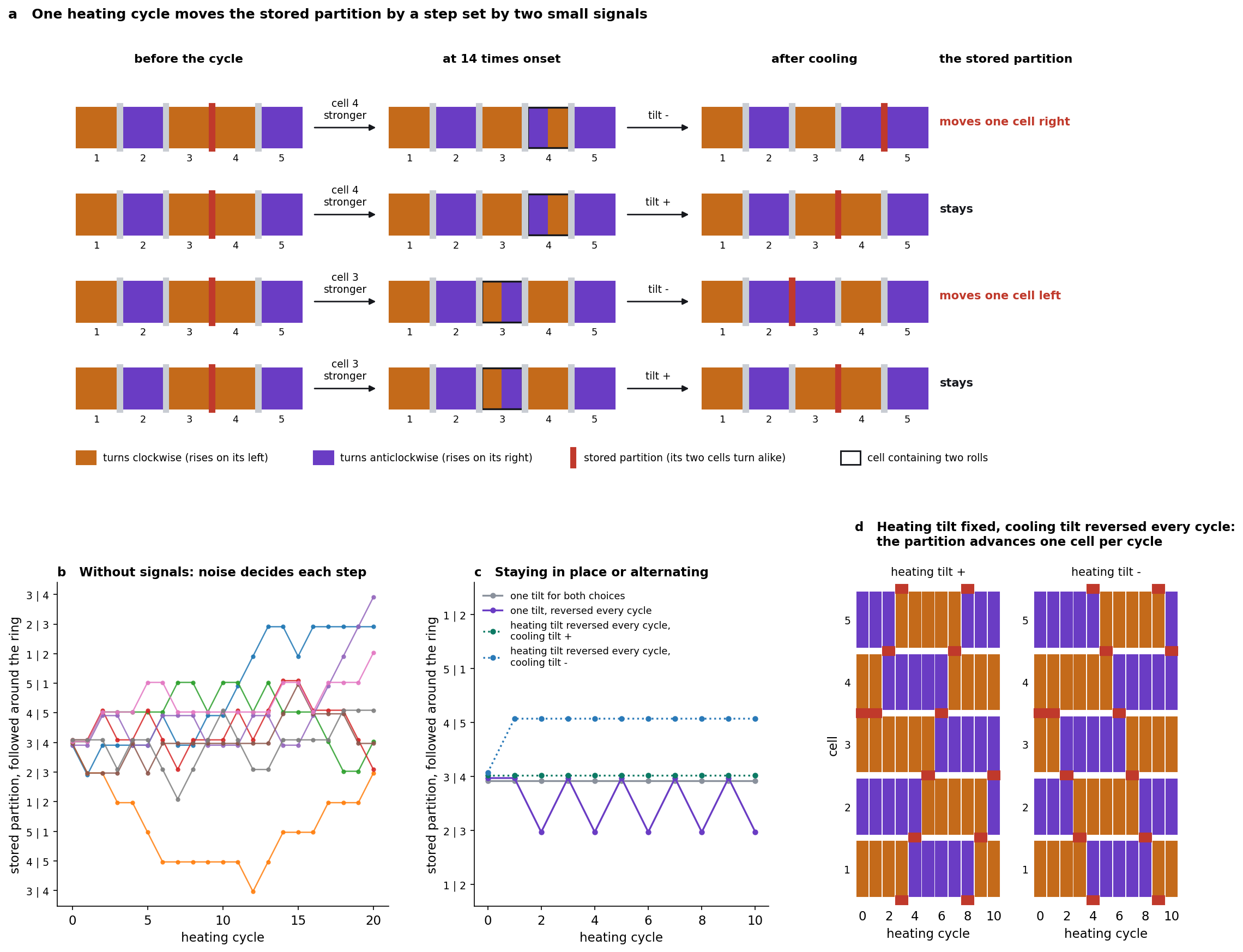}
\caption{A heating cycle moves the stored position (ring of five, $G = 20$, two dimensions; each cycle from two to
fourteen times the onset and back, slowly between $11$ and $14$ and between $6$ and $3$). (a) The ring before the cycle,
at its hottest and after it, for the four combinations of two signals: during heating the buoyancy of cell 3 or cell 4
raised by $0.1\%$; during cooling a tilt of the bottom temperature of cells 3 and 4, warmer on the left ($+$) or right
($-$) side of each cell, by $0.3\%$ or $1\%$ ($16$ runs per combination). Orange: a roll turning clockwise, rising on its
left; purple: anticlockwise; red bar: the partition between two cells that turn alike; outlined: a cell containing two rolls. (b) Without signals: the stored partition after each cycle in eight runs with noise, followed around the ring.
(c) A tilt of $0.3\%$ in every cell: one tilt for both choices, of fixed sign or reversed at every cycle, and a heating
tilt reversed at every cycle with a fixed cooling tilt. (d) A heating tilt of fixed sign ($+$ or $-$, $0.3\%$) and a
cooling tilt reversed at every cycle, both in every cell: the senses of the five cells before the first cycle and after
each cycle (colours as in a), with the stored partition in red; the ring closes between cell 5 and cell 1.}
\label{fig:cycles}
\end{figure*}

On cooling, the cell with two rolls returns to one roll at the second pitchfork, where its two rolls stop being mirror
images, and a small signal again decides which roll remains. A tilt of the bottom temperature of the two cells beside the
old partition, warmer on one side of each cell by $0.3\%$ or $1\%$ of the temperature difference, keeps the roll that
rises on the warmer side. The two rolls turn in opposite senses, so this choice sets where the partition between rolls of
the same sense forms again. If the remaining roll turns as the cell turned before the cycle, the partition forms at its
old place; if it turns the other way, the partition forms on the far side of that cell. The signal during heating
therefore sets the direction of a possible step, and the signal during cooling decides whether the step is taken. One
cycle moves the stored partition one cell to the right, one cell to the left or not at all, in all $16$ runs of each of
the four combinations [Fig.~\ref{fig:cycles}(a)]. A cycle takes about eighty diffusion times, close to four hours for
cells $5$~mm deep.

Without signals the noise makes both choices, and the stored partition performs a random walk around the ring. In eight
runs of twenty cycles the partition stayed in place in $51\%$ of the cycles and moved one cell to the left in $21\%$ and
to the right in $28\%$ [Fig.~\ref{fig:cycles}(b)], close to the fractions $1/2$, $1/4$ and $1/4$ of two independent even
choices. The round trips of Sec.~\ref{sec:form}, which reach eighteen times the onset and cool slowly from there, left
the partition in place more often, in $38$ of $56$.

A tilt of the bottom temperature of every cell, warmer on the same side, acts differently at the two choices.
During heating it gives the extra roll to the cell whose warmer side faces the stored partition, so its sign sets the
direction of the step at every position. During cooling it keeps the roll that rises on the warmer side, and so decides
whether the step is taken. A step reverses the sense of the cell it crosses, and the next step in the same direction
needs the opposite sense. A tilt of fixed sign during every heating and a tilt reversed in sign at every cooling therefore
move the partition by one cell in every cycle. In both runs of each sign, after a first cycle that set the phase of the
alternation, the partition advanced by one cell in each of the nine following cycles, in the direction set by the
heating tilt [Fig.~\ref{fig:cycles}(d)]. The cooling signal is alternated externally; the fluid stores the position and the senses of rotation on which it acts. After five steps it returns to its place with every sense reversed, so it
passes through all ten states of the ring of five, and the ring counts heating cycles modulo $2N$. The other
combinations do not count [Fig.~\ref{fig:cycles}(c)]. With a heating tilt reversed at every cycle and a fixed cooling tilt, the partition stays in place, after at most one step in the first cycle. With one tilt for both choices it stays in place if the sign is fixed ($0.3\%$,
ten cycles) and moves back and forth between two neighbouring partitions if the sign is reversed at every cycle, for
amplitudes from $0.1\%$ to $1\%$ applied during the two choices or throughout the cycle.

In 32 runs with independent noise for each direction, lasting 30 cycles each, the partition advances with the expected reversals of rotation in all 1,856 cycles that follow the first one; eight runs with half the time step give all 72 expected advances over ten cycles (SM, Sec.~S12).
With conduction and heat storage in the glass the rules are unchanged: in eight runs for each direction, cycles from
twice to fourteen times the onset advanced the defect in all $72$ cycles that followed the first, forwards with a
heating tilt of $+0.3\%$ and backwards with $-0.3\%$, and a heating tilt reversed at every cycle with a fixed cooling
tilt kept it in place in all $80$ cycles.

The counter works in three dimensions. In the narrow trough with glass partitions, cycles from $1.6$ to $7$ times the
onset pass both thresholds of Fig.~\ref{fig:coexist}(b): in every cycle the extra roll forms at $5.15$ to $5.2$ times the
onset and the partition returns at $2.3$ to $2.4$. With a bottom tilt of $+0.3\%$ in every cell during heating and a tilt
reversed at every cooling, the defect advanced by one partition in each of the five cycles after the first and passed
from the last partition of the ring to the first; with $-0.3\%$ during heating it moved backwards by one partition per
cycle, also across the closure of the ring; with a heating tilt reversed at every cycle and a fixed cooling tilt it moved
half a cell and back and ended every cycle at its starting partition [Fig.~\ref{fig:coexist}(c)]. Each sequence was the
same in four runs with independent noise and on grids with $8$ and $12$ radial points per cell. As in two dimensions,
the first cycle of a counting run returned the defect to its old place, because the alternating cooling tilt began with
the sign that takes back the half-step made on heating; a run whose cooling tilt began with the opposite sign advanced
the defect in every cycle from the first (Movie~S1).

\begin{figure*}[tbp]
\includegraphics[width=\textwidth]{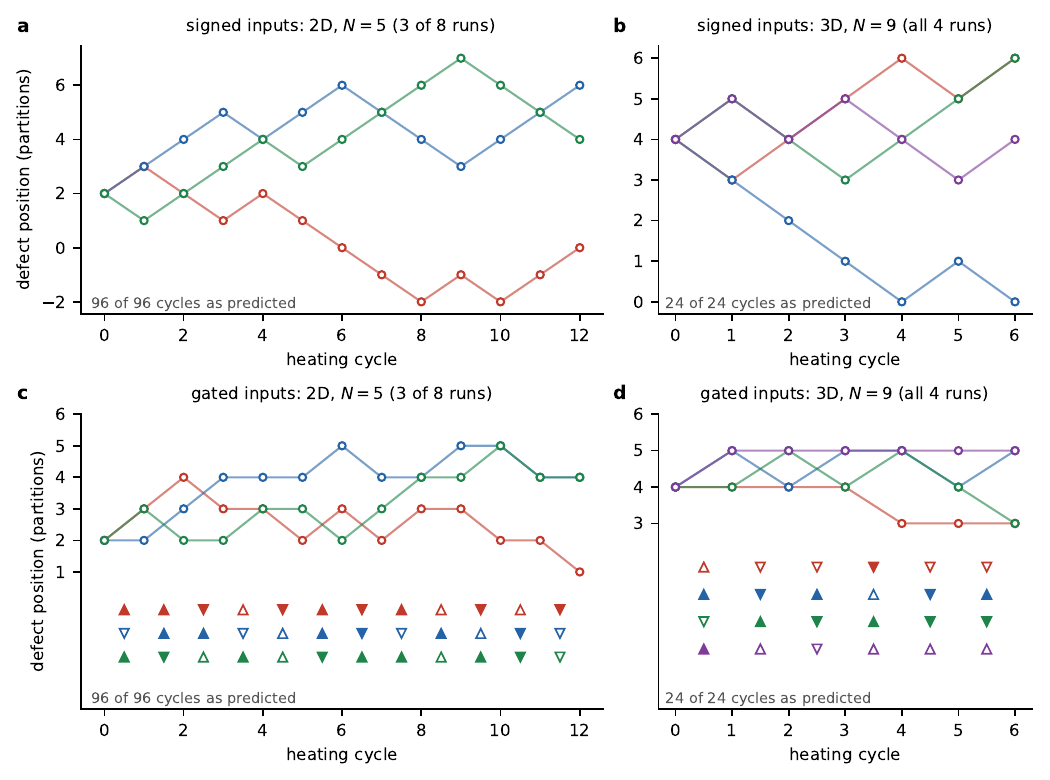}
\caption{The ring adds signed inputs and gated signed inputs. (a,b) Each heating cycle carries a bottom tilt of $\pm0.3\%$ in every cell during heating,
with a random sign $u_k$, and a tilt alternating in sign during cooling. Lines: the position predicted by
Eq.~(\ref{eq:add}), recorded before the runs and drawn as the running sum without the modulus; circles: the partition
measured after each cycle, placed on the same branch. (a) Two dimensions, ring of five with glass partitions, three of
eight runs; all $96$ cycles of the eight runs agree with the prediction. (b) Three dimensions, narrow trough, ring of
nine with glass partitions, all four runs; $24$ of $24$ cycles agree. (c,d) The same rings when the sign of the
cooling tilt is an input too; lines: Eq.~(\ref{eq:gated}), recorded before the runs. Triangles give the inputs of each run
in its colour: the direction is the sign $h_k$ of the heating tilt, and a filled triangle marks a reversal of the cooling
tilt, $x_k=1$, for which the term is added. (c) Three of eight runs; all $96$ cycles agree. (d) All four runs; $24$ of
$24$ cycles agree.}
\label{fig:add}
\end{figure*}

The step rule turns the counter into an adder. A cooling tilt that alternates in sign keeps the ring in the phase in
which every cycle takes the step, whatever its direction, because each step reverses the sense of the cell it crosses
and the next cooling tilt has the sign that a step in either direction requires. The heating tilt then selects only the
direction. If its sign $u_k = \pm1$ is chosen freely at every cycle, the defect after $K$ cycles stands at
\begin{equation}
j_K = j_0 + \sum_{k=1}^{K} u_k \pmod N ,
\label{eq:add}
\end{equation}
so the ring adds a sequence of signed inputs, with the overall sense recording the parity of the number of steps. This
prediction was recorded before the runs for random sequences of signs. In eight two-dimensional runs of twelve cycles
with glass partitions, each with its own sequence and its own noise, and in four three-dimensional runs of six cycles in
the narrow trough, the defect stood at the predicted partition after every cycle: $96$ of $96$ and $24$ of $24$
[Fig.~\ref{fig:add}(a,b)]. The same heating cycle with the same signals in all cells therefore increments, decrements or holds
the stored number, and the order of the inputs does not matter for the result, as for an integer sum. This is the
operation of an up/down counter, or of a register that accumulates signed inputs modulo $N$.

Three binary inputs written as signs displace the defect by $2m-3$ partitions, where $m$ is the number of positive signs.
The four possible displacements are different modulo $5$ and modulo $9$, so the position after three cycles gives the
arithmetic sum of three bits. The addition runs contain $96$ sequences of three consecutive cycles, which cover all eight
combinations of the inputs, and the displacement gives the correct sum in every one.

If the sign of the cooling tilt is free as well, each cycle accepts two inputs. Let $h_k=\pm1$ and $c_k=\pm1$ be the signs
of the heating and cooling tilts in cycle $k$, and let the overall sense $s=\pm1$ be labelled by the sign of the cooling
tilt that leaves the ring in it. Heating moves the defect by half a step in the direction $h_k$, into the cell that takes
the extra roll. Cooling completes the step or takes it back, whichever leaves the ring in the sense $c_k$:
\begin{equation}
(j,s)\longmapsto\left(j+h_k\,\frac{1-c_k s}{2}\pmod N,\ c_k\right).
\label{eq:rule}
\end{equation}
Counting, addition and the sequences that hold the defect in place are special cases of this rule, which agrees with all
$518$ cycles that follow a first cycle in the counting, holding and addition runs with tilts shared by all cells and glass
partitions, and in a repetition of the forward counting runs without conduction along the glass (SM, Sec.~S18). Since the
sense left by one cycle is the sign $c_{k-1}$ of its cooling tilt, the defect moves only when the cooling tilt reverses.
With $x_k=(1-c_kc_{k-1})/2$, equal to one for a reversal and zero otherwise, and with $c_0$ the initial sense,
\begin{equation}
j_K = j_0 + \sum_{k=1}^{K} h_k x_k \pmod N .
\label{eq:gated}
\end{equation}
The ring multiplies each sign $h_k$ by the gate $x_k$ and accumulates the products, which is the scalar product of a
sequence of signs with a sequence of bits. Eight two-dimensional runs of twelve cycles and four three-dimensional runs of
six cycles in the narrow trough, all with glass partitions and with the four combinations of sign and gate equally often in
random order, were compared with Eq.~(\ref{eq:gated}), evaluated before the runs. The defect stood at the predicted
partition after every cycle, $96$ of $96$ and $24$ of $24$ [Fig.~\ref{fig:add}(c,d)].

The same rule limits what one ring can compute. The $2N$ states form a closed chain in which each step changes the
partition by one and reverses the sense. Heating moves the defect by half a step along this chain and cooling by
another half, so two neighbouring states can arrive at the same state but cannot pass each other. A sequence of heating
cycles therefore keeps the cyclic order of the states: it can shift them together or merge them, and it cannot exchange
two of them, even when the tilts are chosen separately for each cell (SM, Sec.~S18). A single ring is thus an
accumulator with one stored number and not a general-purpose computer.

\section{Sequence-dependent heat transport}\label{sec:transport}

Moving the junction changes which cells face warm
rising water and which face cold sinking water across a partition. Once the heating signals have been removed, a heat
source added to the same cell can therefore have a different response according to the position left by the earlier
sequence.

\begin{figure*}[tbp]
\includegraphics[width=0.91\textwidth]{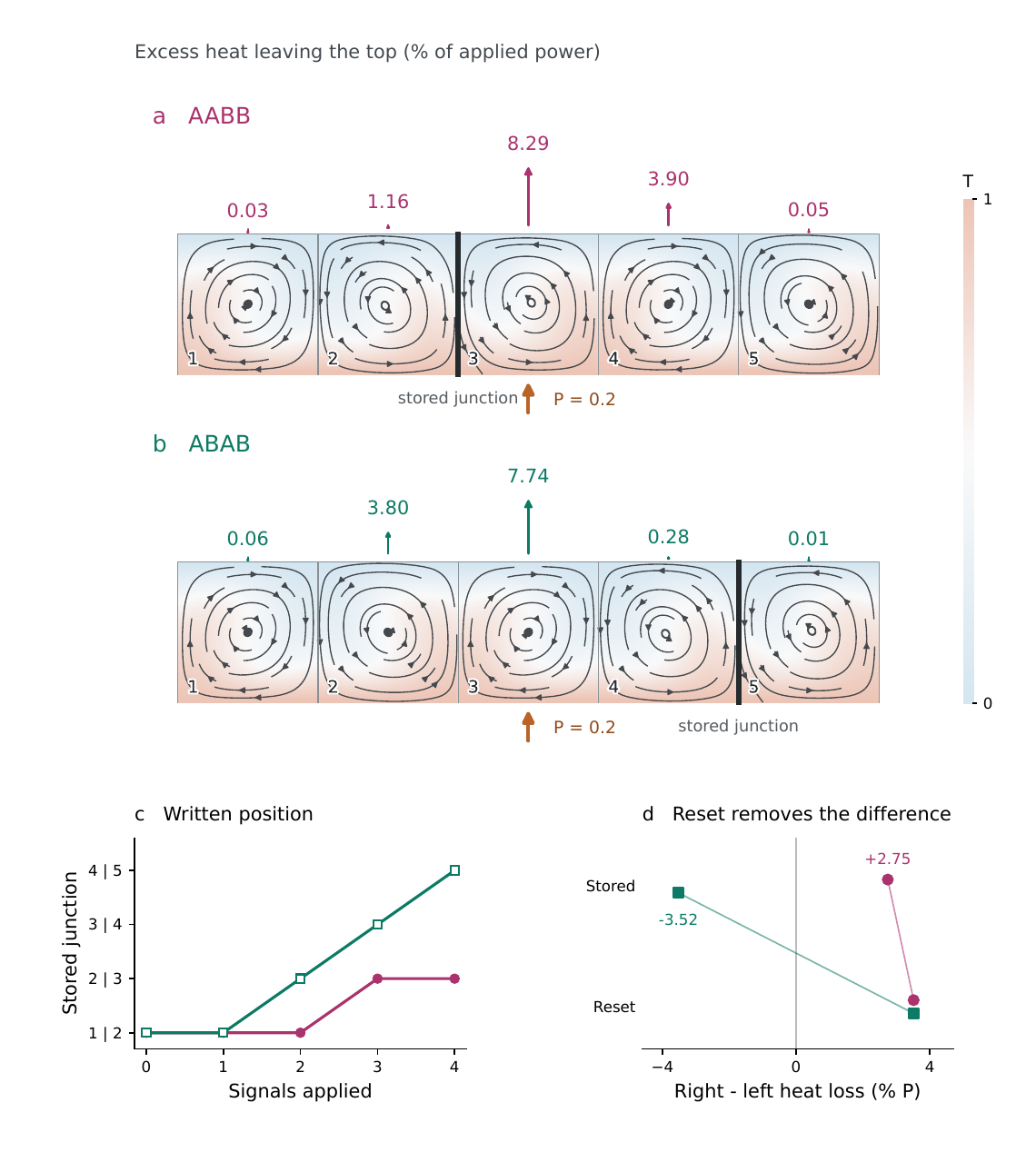}
\caption{A written sequence changes the response to a later heat load (two-dimensional ring, $N=5$, $G=20$, glass
partitions).
(a,b) Retained temperature and streamfunction fields after $AABB$ and $ABAB$, with positive initial orientation.
The black mark is the stored junction. Fields are shown before the load; arrows above each cell give its measured
incremental top heat loss while power is later added to cell 3, in percent of the added power.
(c) Junction position after each signal; eight runs per sequence, on the grid of 24 intervals per cell, follow the indicated path.
(d) Paired directional responses, Eq.~(\ref{eq:transport}), before and after both histories are erased and given the
same write. The load changes neither the junction position nor the orientation. All measurements use the conservative
heat update; the observation interval, base heat capacities and reservoir coupling are specified in the Supplemental Material.}
\label{fig:transport}
\end{figure*}

Two sequences use the same positive tilt during heating. During cooling, signal $A$ has a positive tilt and signal $B$
a negative tilt, each of magnitude $0.003$ in every cell. Let $j\in\mathbb{Z}_5$ label the junction between cell $j+1$
and the next cell, and let $s=\pm1$ be the sign of the sum of the five centre circulations. In each cycle the cooling sign $c=+1$ for $A$ and $c=-1$ for $B$ sets the new orientation, and the junction advances if it differs from the orientation already
stored:
\begin{equation}
(j,s)\longmapsto\left(j+\frac{1-cs}{2}\pmod 5,\ c\right).
\label{eq:sequence}
\end{equation}
This is Eq.~(\ref{eq:rule}) with $h_k=+1$.
Starting with $j=0$ and $s=+1$, the sequence $AABB$ contains one such reversal and ends with the junction between
cells 2 and 3. The sequence $ABAB$ contains three reversals and ends between cells 4 and 5. Both finish with $s=-1$.
They contain the same numbers of the two signals, have the same duration and the same first and last signals, but leave
different positions [Fig.~\ref{fig:transport}(a,b)]. In all 48 runs with glass partitions the ring passes through the
intermediate states of Eq.~(\ref{eq:sequence}) and keeps the final state after the tilts are removed. The comparisons
include both initial orientations, a smaller time step and a finer grid (SM, Sec.~S13).

After the writing signals are removed, the same additional power $P$ is applied to cell 3 in copies of the two retained states.
Each base has a finite heat capacity and exchanges heat with a reservoir; the top temperature remains fixed. A
copy without the additional power, started from the same state, gives the incremental top heat loss $\delta Q_i$ of each cell.
The difference between its two neighbours,
\begin{equation}
\mathcal{D}=\frac{\delta Q_4-\delta Q_2}{P},
\label{eq:transport}
\end{equation}
is $+0.0275$ after $AABB$ and $-0.0352$ after $ABAB$ on the grid of 24 intervals per cell. The sign of the imbalance is
reversed, and its difference is $0.0626$ of the applied power. Refining from 24 to 32 intervals changes this difference
to $0.0618$, a change of $1.4\%$; halving the time step leaves it unchanged at the quoted precision. The stored position therefore redistributes heat between the neighbouring cells: the difference in the source-base temperature between the
two histories is only about $7\times10^{-6}$ of the reference temperature difference.

The loads leave the stored junctions and circulation orientations unchanged. Cooling both histories below onset and
writing the same junction with the same orientation makes their later responses agree to numerical round-off
[Fig.~\ref{fig:transport}(d)]. The difference thus follows the retained state, rather than an irreversible alteration
of the cell geometry. Rotating the source and the junction together gives the same heat-loss pattern, as the symmetry
of the identical cells requires; the five relative placements and the full energy balance are given in SM, Sec.~S13.

\section{A device}\label{sec:experiment}

A ring of nine cells $5$~mm deep, with glass partitions $0.4$~mm thick between a heated base and a cooled lid, starts
convecting at a temperature difference of about $2.2$~K; the heating is kept near $2.3$~K during the write and near $4.3$~K during storage;
the thermal diffusion time over the depth is $175$~s, and a write with its settling takes about half an hour (SM). The
stored position can be measured without seeing the flow. Across a mirror partition the temperatures on the two sides
differ only through the small difference in strength of the two rolls, whereas across the partition between rolls
turning alike warm water faces cold; at the storage heating that partition carries about twenty-five times more heat than any
other, a temperature difference of order $0.1$~K between its faces (SM). A pair of thermocouples on each partition
therefore gives the position.

Cells of unequal size start convecting at slightly different heatings [Fig.~S4(d); SM], but in the state of rest their temperature profiles are
the same and no heat crosses the partitions; they give the ring a preferred position, which ordinary write signals
override when the onsets agree to about one percent. Unequal heating of the base acts more strongly. A cell with a
warmer base warms the facing sides of its neighbours through the partitions before convection begins, which is a frozen
write signal of its own. If the write signal is removed at the write heating, where the pinning is weak, this frozen
signal moves the new wall to the position it prefers; if the signal is kept on until the heating reaches storage, the
write lands on target whenever the signal is about three times the spread of the base temperatures.

The operations of Sec.~\ref{sec:compute} need the change of form. In the trough of Fig.~\ref{fig:device}(a) the
junction keeps its single-roll form until the flow becomes time dependent (Sec.~\ref{sec:form}), so a ring that steps or
counts is built as the narrow trough of Fig.~\ref{fig:forms3d}. For water at $20\,^\circ$C and a depth of $10$~mm, the
first onset of the narrow ring of nine lies at a temperature difference of $0.48$~K. The two forms of the defect then
coexist between about $1.0$ and $2.6$~K, and a counting cycle runs from $0.8$ to $3.4$~K, over which the viscosity of
water changes by less than ten percent, so that the Boussinesq equations apply. The cells are $10$~mm long along the ring
and $4$~mm wide, the glass partitions about $0.8$~mm thick, and the thermal diffusion time over the depth is $700$~s; a
cycle with the slow passages through the two thresholds used here lasts about nine hours. In the wider trough of
Fig.~\ref{fig:device}(a), a ring that only stores and rewrites a position can be shallower, as described above.

A bottom tilt of $0.3\%$ of the applied temperature difference is $3$ to $8$~mK across a cell of the narrow ring, at the
cooling and heating choices respectively. Because the same tilt acts on every cell, two thin-film heaters under each cell,
wired in two common circuits, provide both signals. A difference of $10^{-5}$ in buoyancy at the heating choice
corresponds to about $25~\mu$K in the temperature difference across a cell. This is a dimensional conversion: the
simulations vary the buoyancy coefficient at fixed thermal boundary conditions with numerical noise of fixed strength,
whereas a change of base temperature in the laboratory also changes the heat exchanged through the partitions. The
smallest difference that a laboratory ring resolves therefore depends on the thermal forcing and the measured
fluctuations together; the tilts of a few millikelvin used for counting exceed it by two orders of magnitude.

\section{Discussion}\label{sec:discussion}

The memory described here is a property of the arrangement, not of the fluid. Each cell contributes a thermal vortex
closed by the distortion of its own temperature profile, which stores one bit. Partitions that pass heat make
neighbouring vortices prefer mirror images, and an odd ring cannot satisfy that preference everywhere; it stores one of
$2N$ states, $N$ positions of the partition between rolls turning alike and two overall senses. The same instability
writes and erases the record, the higher levels of the ring branch from it and pin it, and the distance above onset
decides whether the record is open to a signal or protected from it. Far above onset the defect changes form, from a
partition between rolls turning alike to a cell with two rolls. The subcritical bifurcations leave both forms
stable over a threefold range of heating in two dimensions and over a factor of two to three in the narrow
three-dimensional trough. On cooling the defect returns to the same place or the next one;
its position remains the record, whichever form it takes.

Small signals present at the two choices between mirror images compare the cells beside the defect and move it by one
cell in either direction or leave it in place. A signal shared by all cells, fixed at one choice and alternating at the
other, moves the defect by one cell in every cycle, so that the ring counts; when the sign of the fixed signal is
chosen anew at every cycle, the position becomes the sum of the signs modulo $N$, and the cooling signal selects which of
them are counted. Without signals the defect walks at random.
The heating cycle plays the
part of the pump in a parametron~\cite{Goto1959}: it supplies the power, sets the clock, and brings the ring to the
moments at which small signals decide. In convective logic gates each cell stores a bit as its number of
rolls~\cite{Bartlett2022}; here the ring stores one variable with $2N$ values in the position of a defect that no single
cell carries, and the operations act on that position. The operations need the second form of the defect and its
coexistence with the first. Both occur in two dimensions and in the three-dimensional narrow trough, where the side walls
keep the roll axes radial and the flow steady through the whole cycle; in the wider trough the flow becomes time dependent
before the defect changes form, and the ring stores and rewrites a position without stepping it. Three ingredients are
therefore needed: an odd closure of a coupling that favours opposite states, so that a defect is required; a second form
of the defect reached through a subcritical symmetric bifurcation, so that two forms coexist; and a global control that
crosses both thresholds.

Two sequences of the same signals in different
orders leave junctions at different positions and reverse the imbalance in heat loss between the neighbours of a heated
cell. Erasing and rewriting the same state removes the difference. The stored variable therefore enters the subsequent transport, through the temperature and circulation fields that carry both the record and the heat.

Used as a device, the ring accumulates slow thermal signals. A small temperature difference across the cells at the
moment of the heating choice is reduced to its sign and added to the stored sum, so that after many cycles the position
would give the net excess of one sign, modulo $N$, without electronics in the water. The record lasts as long as the
heating is maintained and is lost below onset. With cycles of about nine hours in a trough $10$~mm deep the ring does not
compete with electronic arithmetic; it is a fluid system in which the stored number, the operation and the clock can all be
followed in the temperature and velocity fields. Operations that exchange stored values would require several
rings coupled to one another, which are not examined here.

The position of the defect could also determine whether heating merely reads the record or moves it. In an ideal ring,
rotating a stored circulation pattern leaves the mean water temperature and total heat loss through the lid unchanged.
A heater fixed to one cell, however, can lie next to the defect in one preparation and farther from it in the other.
The rolls beside the defect are already weakened by heat exchange across the partition
(Sec.~\ref{sec:form}), so under a sufficiently strong pulse an extra roll might form in one preparation but not in the
other. The distinction would be measured after the pulse: does the same heating excursion leave one junction in place
but return the other to a different partition? Varying the pulse power at fixed duration would test whether there is a
range in which the stored position determines whether the junction stays pinned or moves.

The write is a two-component version of the symmetric write of one roll, with a law that depends on the bias, the noise
and the rate of the sweep in the same combination. Rings of other cells coupled through a shared boundary that favours opposite states would carry the same
mechanism wherever that coupling and an odd closure can be arranged.

\section*{Use of AI tools}
The comparison of the critical mode of the ring with that of the cell model and the numerical checks of the
constructions were carried out with FieldBridge~\cite{FieldBridgeSoftware}. The AI assistant Claude (Anthropic) was used
under the author's direction for writing simulation and analysis code, running simulations, preparing figures and
editing the text. The author checked the results and takes full responsibility for the content.

\section*{Data availability}
The numerical records of the writing, storage, continuation, grid-refinement, comparator, counting, addition, gated-sum
and heat-transport calculations, the predictions recorded before the addition and gated-sum runs, and the simulation and
analysis scripts with their input files are deposited in Zenodo~\cite{ConvectionSoftware}.


\bibliography{refs}

\clearpage\onecolumngrid
\pagestyle{empty}
\newcount\smpage \smpage=1
\loop
\thispagestyle{empty}%
\begin{center}\includegraphics[page=\the\smpage,width=\textwidth,height=0.97\textheight,keepaspectratio]{SM.pdf}\end{center}
\clearpage
\advance\smpage by 1
\ifnum\smpage<26 \repeat

\end{document}